# Sensor reactivity and generalization limits in mouth-near MOX recordings for emotion recognition

A design-aware secondary analysis of the Affective Air Quality dataset

**Nicolai Plintz[1], Marcus Vetter[2] and Dirk Ifenthaler[1,3,4]**

[1] University of Mannheim, Mannheim, Germany
[2] Technische Hochschule Mannheim, Germany
[3] Curtin University, Perth, Australia
[4] University of Eastern Finland, Finland

## Abstract

Mouth-near metal-oxide gas sensors may respond to breath-related perturbations, but sensor reactivity does not establish generalizable affect inference. We reanalyzed the Affective Air Quality (AAQ) dataset using technical quality control, fixed-duration observation windows, training-fold preprocessing, and validation across participants and film stimuli. After excluding one failed headset recording, 22 participants contributed 264 emotional-video trials and 176 breathing tasks. The volatile organic compound (VOC)-labeled channel showed a consistent unfiltered response during instructed breath holding. For the initial and pre-strip breathing tasks, the median paired headset-minus-desktop response was -3.41 ADC counts, with a descriptive 95% participant-bootstrap interval of -4.89 to -1.87. Breath-strip administration was associated with a larger baseline shift than the control condition. In contrast, the reference random-forest model achieved four-class balanced accuracy of 29.9% for unseen participants and 26.5% for jointly unseen participants and films, against a nominal 25% chance level. Continuous arousal and valence predictions did not show a convincing improvement over simple training-set baselines. Clip duration alone classified stimulus categories perfectly when films were shared between training and testing. These results support task-related sensor reactivity while limiting claims about generalizable affect prediction. They neither establish a purely respiratory origin nor exclude small affect-related effects. Independent physiological and chemical references, more diverse stimuli, and validation matched to the intended application are needed to establish affect specificity.

## 1 Introduction

Emotional states can alter the chemical composition of human sweat, and these changes could act as chemosignals between humans [1], [2]. Corresponding changes have been reported for breath [3], [4], [5] and for skin emissions under stress [6]. These findings are based on analytical instruments such as mass spectrometry or ion mobility spectrometry [2], [3], [5], [7] rather than on low-cost wearable sensors. Initial attempts to detect affective states from breath or skin emissions with gas sensors already exist [7], [8], [9] and may offer a practical route to recording signals near the face during human activity. The Affective Air Quality (AAQ) dataset makes such recordings available alongside emotional-video tasks and subjective ratings [10], [11]. This creates an opportunity to distinguish two often-conflated questions: whether a sensor responds to a relevant perturbation, and whether its output supports the intended inference about a person’s emotional state. Cinema-air measurements have shown reproducible changes in chemical composition during films [3]. Such findings motivate affect-related sensing, but they do not establish that an uncalibrated wearable metal-oxide (MOX) array can infer individual affect. MOX responses depend on material properties and environmental conditions, including temperature and humidity [12]. Near the mouth, changes in chemical composition can therefore coincide with changes in airflow, moisture, temperature, breathing behavior and sensor exposure. Without independent references, a channel response cannot be assigned uniquely to one of these mechanisms.

Prediction creates a separate identification problem. When each participant watches the same small set of films, person-independent validation still exposes the model to the test films during training. Features can encode stimulus properties rather than a transferable relationship with affect. The appropriate test partition depends on the intended use [13]. Information that supports an experimental label may be inappropriate evidence for a more general sensing claim [14]. Fixed observation lengths address one possible route through stimulus duration, but do not remove all stimulus-specific structure.

We use AAQ as a case study of sensor evaluation under these constraints. Our contribution is an integrated assessment of technical validity, responses to existing control tasks, and predictive generalization. We ask three questions. First, are task-related headset responses consistent across participants and distinguishable from simultaneously recorded desktop responses? Second, do sensor features improve prediction of subjective ratings beyond training-set baselines? Third, how does stimulus structure affect apparent classification performance when participants and films are held out separately or jointly?

# 2 Materials and methods

## 2.1 Dataset and analysis population

The released recordings contain $N = 23$ participant sessions with four nominal gas channels on a headset and a matching desktop unit approximately .75 meters away. The nominal channel labels are $NO_2$, ethanol, VOC and CO. Twelve emotional films cover amusement, disgust, relaxation and sadness, with three films per category. The accompanying files contain valence, arousal and familiarity ratings on nine-point scales. The protocol also includes instructed breathing tasks and a breath-freshening-strip manipulation [10], [11]. Throughout this article, VOC denotes a channel label, not a calibrated concentration or chemical identification.

We audited the locally supplied gas and rating files before defining the common analysis cohort. All four headset channels in one session reached zero before the first emotional film and remained invalid throughout the relevant tasks. We excluded that session from headset analyses and from paired headset to desktop comparisons, although its desktop recording remained functional. The resulting cohort comprised 22 participants, 264 emotional-video trials and 176 breathing tasks. Ten participants were in the strip group and 12 in the control group. The additional final relaxation exposure after the intervention was not included among the 264 emotional trials.

## 2.2 Timing and signal quality

Timestamps and signals were checked for ordering, missing values, sampling gaps and analog-to-digital converter (ADC) rail values. One session required a +4 h sensor-clock correction to align recording coverage with the experimental timestamps. Its mean acquisition rate was approximately 57.82 Hz and processing therefore used actual timestamps rather than a common nominal sampling rate. A coverage-based clock correction does not prove subsecond synchronization, so cue-offset sensitivity was evaluated separately.

Signals were averaged in 50 ms bins to obtain a 20 Hz grid. Empty bins were interpolated only within windows without a raw timestamp gap exceeding 0.5 s. Boundary coverage had to be within 0.1 s. Windows with more than 1% rail samples in any headset channel were rejected. The same valid cohort was retained across the five main window and filter variants. Bin averaging is not an ideal antialiasing filter. Our analyses address slow signal structure rather than high-frequency vocal or laughter events.

## 2.3 Observation windows and features

The reference emotional-trial window covered seconds 5 to 45 after film onset. Relative levels used the preceding 20 s as baseline. In two of 264 trials this baseline contained the initial breathing task. Sensitivity analyses used the middle 40 s and a 40 s window ending 5 s before film offset (Table B1). These windows equalize observation duration without claiming that the underlying features are mathematically duration-invariant.

For oscillatory features, we used a Butterworth bandpass with SciPy prototype order $N=4$ and cutoffs of 0.1 to 0.7 Hz, applied forward and backward within each analysis window. The bandpass transformation and bidirectional application increase the effective order. The prototype order $N=4$ therefore does not describe the total filter order. Alternative cutoffs were 0.08 to 0.8 and 0.15 to 0.5 Hz. Filtering within windows prevents later breathing tasks from entering emotional-trial windows, but does not eliminate edge effects. The full feature set contained 70 descriptors of level, within-window trend, spectral distribution, oscillation frequency, peak prominence and peak intervals. The reference reduced set contained 45 features after removing eight absolute means, eight ranges, eight standard deviations and one peak count. Additional subsets comprised 28 headset features, 17 desktop features and four oscillation descriptors. The composite covariation measure was the standard deviation of the average of variance-normalized headset channels. It was not magnitude-squared spectral coherence. Appendix A provides operational definitions. These features form the representation of this secondary analysis, not the 248-feature representation of the original AAQ publication.

## 2.4 Responses to breathing tasks and strip administration

Each breathing task comprised an instructed 3 s hold, 5 s exhalation and another 3 s hold. We analyzed local windows from 15 s before to 20 s after the first cue. The unfiltered first-hold response was the mean of the last 0.5 s of the initial hold minus the baseline mean from -15 to -0.5 s. The standardized response divided this difference by the baseline standard deviation. The filtered amplitude ratio compared standard deviations during the first hold and baseline. Because the hold is short and bidirectional filtering mixes neighboring samples, the unfiltered level response is the more direct control endpoint.

The median across tasks was first calculated within each participant, and participants were then summarized with equal weight. For paired location comparisons, we subtracted the desktop response from the headset response within each participant. A subsequent exploratory analysis restricted tasks to the initial task and the task immediately before strip administration. The initial task alone provided a further sensitivity check. All four channels and both unfiltered level and filtered amplitude endpoints were retained. The two devices were not cross-calibrated, so these comparisons do not estimate an isolated effect of distance. The data contain no explicit strip timestamp. For the strip analysis, each participant’s pre-task baseline after administration was compared with the corresponding baseline before administration. Pre- and post-tasks were defined as the breathing tasks immediately before and after the intervening response screens. We then compared the median change in the strip group with that in controls. We also evaluated change in the maximum absolute exhalation deviation. The intervention is a perturbation control, not a calibration standard for a known compound. Allocation was reported as random [11], but compliance was not verified.

## 2.5 Prediction targets and baselines

Continuous subjective arousal and valence ratings are distinguished from the four assigned film categories. The former are the main targets for assessing individual affect prediction. The four-class outcome and binary high/low arousal and valence labels are stimulus labels derived from each film’s assigned category.

The reference model was a random forest with 300 trees and a minimum leaf size of three. Median imputation was fitted separately within each training fold. Linear comparisons used training-fold standardization with ridge regression (alpha=10) or logistic regression ($C=1$). Model performance was computed from pooled out-of-fold predictions: mean absolute error (MAE) and $R^2$ for ratings, and balanced accuracy (BA) for classification. No participant-centering of target ratings was performed for prediction.

Training-set median and mean predictors provided simple baselines. We report MAE gain as baseline MAE minus sensor-model MAE, so positive values favor the sensor model. The training median is directly relevant to absolute error, whereas the training mean is included for comparison. This emphasis on baseline-relative rating performance was chosen during manuscript development after inspecting the reanalysis and is not a preregistered endpoint hierarchy. For prediction in new participants exposed to known films, we also used each film’s mean rating among training participants. A separate random forest predicted residuals around those training-film means. This tests incremental information beyond the known film, not prediction for unseen films. Clip duration alone was evaluated as a diagnostic predictor of experimental labels.

## 2.6 Validation across participants and films

Leave-one-subject-out (LOSO) validation held out each of the 22 participants while retaining the same films in the remaining participants. Joint generalization used five participant groups crossed with three film groups, each containing one film per category. For each of the 15 folds, training excluded every test participant and every test film, not merely their intersection. Each trial received exactly one out-of-fold prediction. The reference film assignment followed alphabetical order within each category and was not selected based on performance. Figure 1 illustrates the distinction.

Figure 1. Schematic of the validation questions. Each cell denotes a participant-film observation. LOSO tests a new participant on films represented in training. The schematic displays a held-out block for clarity. Crossed validation excludes both the held-out participant group and the held-out film group from training. Gray cells are unused in that fold. The illustration is conceptual and does not show an actual fold assignment.

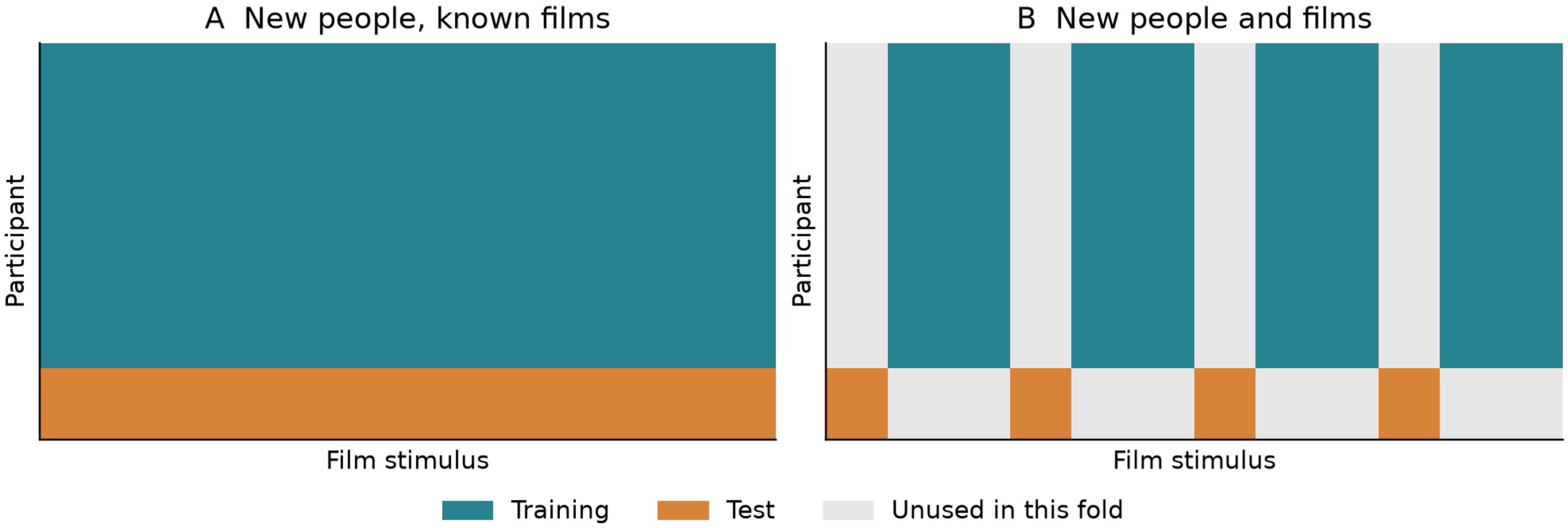

We repeated balanced film allocation with 20 seeded partitions, both with and without participant holdout. These are sensitivity analyses on the same observations, not independent replications. A later exploratory nested LOSO analysis used three inner participant folds to tune a small grid of random-forest and regularized linear parameters. It did not replace the fixed reference analysis and did not provide nested tuning for the joint participant-film task.

## 2.7 Statistical uncertainty and exploratory tests

For central prediction estimates, 95% percentile intervals used 3,000 resamples of participants and films, resampling films within each class. This follows the rationale of separate resampling for crossed data [15], but uses fixed out-of-fold predictions without refitting. The intervals therefore describe conditional sampling variability and omit part of model-training uncertainty. Limiting to three films per category reduces precision and limits population interpretation. Incremental comparisons against the known-film baseline used 5,000 participant-only resamples, conditional on the observed films.

Control-response intervals used 10,000 participant-level bootstrap resamples. Unpaired group resampling was used for strip-group differences. First-hold and related endpoints were evaluated with participant-level Wilcoxon tests, with Benjamini-Hochberg (BH) adjustment across 48 channel-endpoint tests. Strip endpoints used two-sided tests with 19,999 label permutations, a plus-one correction and adjustment across 16 tests. The paired location analysis reports descriptive pointwise intervals for all 24 combinations of channel, endpoint and task subset, without additional significance tests.

Prediction permutation tests used a separate five-fold participant-grouped scheme with the same 300-tree model in the observed and permuted analyses, with 999 permutations per test and one-sided p-values with a plus-one correction. Ratings were permuted within participants. Four-class labels were permuted within participants and, separately, across films synchronously for all participants. The binary quadrant tests used film-synchronous permutations. Restricted exchangeability is important for dependent observations [16]. The six tests were adjusted together. Their p-values belong to the grouped five-fold statistics, not the LOSO or crossed scores.

Further exploratory analyses included 135 within-person feature-rating correlations and mixed models with participant and film intercepts, person-centered ratings and elapsed session time. Appendix B summarizes these diagnostics and the analysis chronology.

# 3 Results

## 3.1 Task-related sensor responses

Across all breathing tasks, the median of participant-level VOC first-hold responses was -3.83 ADC counts (95% interval -5.95 to -1.78, Wilcoxon $p<0.001$, BH $q<0.001$). The standardized response was -1.61 baseline standard deviations (-1.95 to -1.44), with negative participant medians in 21 of 22 participants. The median filtered amplitude ratio was 0.376 (0.248 to 0.519). The desktop ratio was 0.685 (0.612 to 0.734) without a desktop level response (median 0.01 counts), so ratios below one partly reflect the comparison of a 3 s window with a 14.5 s baseline. The paired headset-minus-desktop ratio difference was -0.383 (-0.419 to -0.135). These summaries support a consistent response to the instructed task, but do not establish that every task was performed identically or identify its mechanism.

Across all tasks, the median paired headset-minus-desktop difference was -3.84 counts (-6.06 to -1.77). It remained negative when restricted to the initial and pre-strip tasks: median headset minus desktop -3.41 counts (-4.89 to -1.87), negative in 21 of 22 participants (Fig. 2A). Initial tasks alone yielded -2.49 counts (-4.98 to -0.66), negative in 18 participants. Thus, the paired contrast did not depend on post-strip tasks. In contrast, the initial-task filtered amplitude-ratio difference had an interval spanning zero (-0.565 to 0.072). Table 1 includes all four nominal channels, avoiding selection of the strongest channel as the sole result.

Table 1. Control responses in ADC counts. Hold response is the headset median across participant-level task medians. The paired contrast uses initial and pre-strip tasks only. The last column compares within-person post-minus-pre baseline changes between strip and control groups. All intervals are pointwise 95% bootstrap intervals. Paired intervals are exploratory. Nominal channel labels do not establish chemical selectivity. Hold and paired analyses use $n=22$. Strip and control groups use $n=10$ and $n=12$.

| Headset channel | Hold response [95% interval] | Head minus desk before strip [95% interval] | Strip minus control change [95% interval] |
| --- | --- | --- | --- |
| $NO_2$ label | -3.16 [-4.04, -2.27] | -2.39 [-3.95, -1.75] | 144.16 [86.31, 256.32] |
| Ethanol label | -5.49 [-6.74, -2.92] | -4.82 [-6.52, -2.12] | 73.41 [54.13, 175.19] |
| VOC label | -3.83 [-5.95, -1.78] | -3.41 [-4.89, -1.87] | 72.53 [50.34, 198.19] |
| CO label | -9.20 [-21.45, -5.08] | -10.34 [-15.77, -4.99] | 62.06 [35.83, 140.81] |

Strip-group VOC baseline changes had a median of +71.45 counts, compared with -1.09 in controls (Fig. 2B). The difference was +72.53 counts (95% interval 50.34 to 198.19, permutation $p=0.0004$, BH $q=0.0009$). All four headset baseline-change endpoints remained below $q=0.001$ in the 16-test strip family. Excluding two control participants whose post-task baseline began before or less than 10 s after the end of the preceding task ($n=10$ per group) gave a VOC difference of +73.17 counts (50.73 to 213.15), with all four headset endpoints at $q<0.01$. This demonstrates a substantial response associated with the manipulation, not a calibrated measurement of oral VOC concentration.

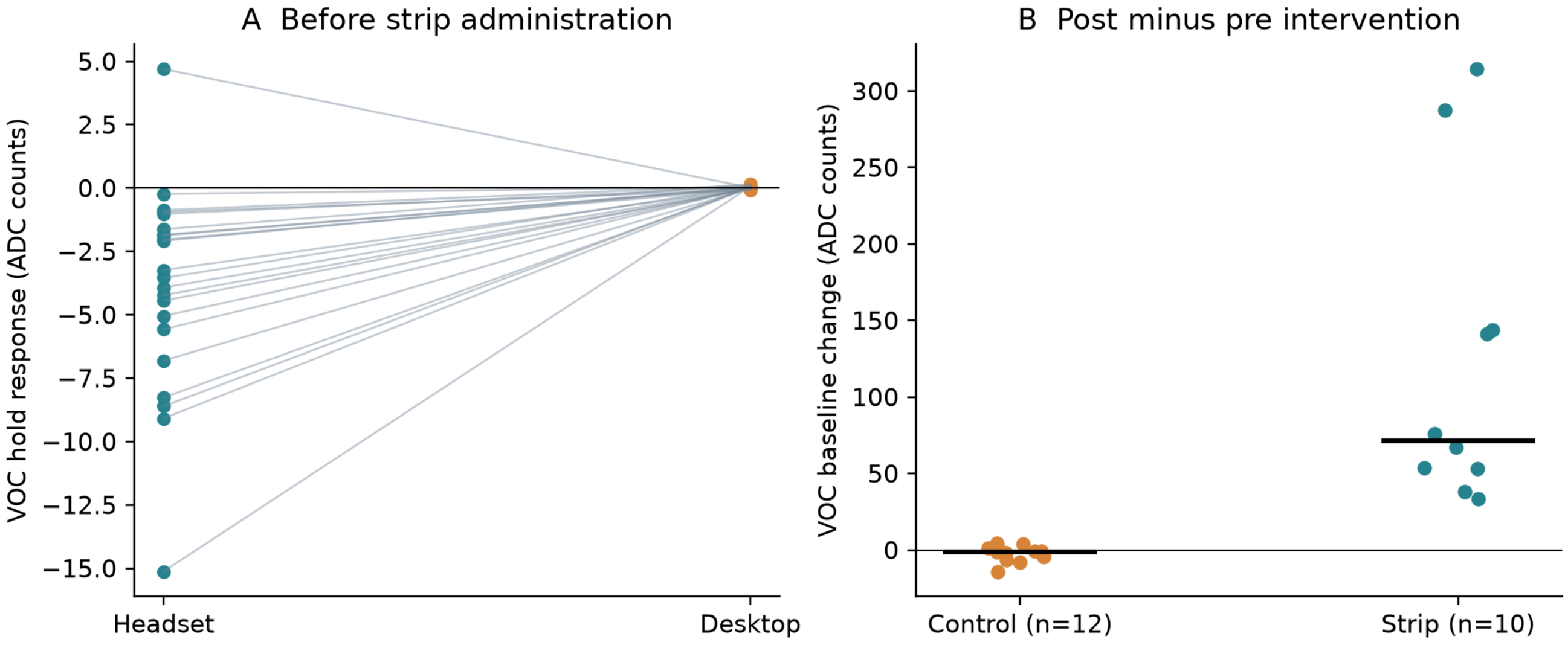

Figure 2. Unfiltered VOC-labeled channel responses. A: Each line joins one participant’s headset and desktop first-hold responses, summarized across the initial and pre-strip tasks. B: Each point is one participant’s post-minus-pre baseline change. Black bars show group medians. Points are jittered horizontally for readability. The intervention changes exposure conditions but does not isolate a chemical mechanism.

## 3.2 Subjective rating prediction

The reduced reference model did not demonstrate a convincing advantage over simple rating baselines (Table 2, Fig. 3). LOSO $R^2$ was -0.095 for arousal and -0.043 for valence. Crossed $R^2$ was -0.132 and -0.053. Arousal MAE exceeded the training-median baseline in both validation schemes. Relative to the training mean, MAE gains were -0.059 (-0.143 to 0.023) and -0.073 (-0.184 to 0.028) for arousal and 0.007 (-0.107 to 0.120) and 0.019 (-0.095 to 0.129) for valence under LOSO and crossed validation. Valence differences were small and their paired uncertainty intervals included zero. Negative $R^2$ indicates performance below the pooled test-target mean benchmark used in that metric. MAE comparisons with training-only baselines provide the directly deployable comparison.

Table 2. Continuous rating prediction using the reference 45-feature random forest. MAE is in rating-scale units. The baseline is the training-fold median. Gain equals baseline MAE minus sensor MAE. Intervals use 3,000 two-way resamples of fixed out-of-fold predictions and do not include full training uncertainty. Each evaluation contains 264 trials from 22 participants and 12 films.

| Rating | Validation | $R^2$ | 95% interval | MAE sensor | MAE median | MAE gain [95% interval] |
|---|---|---|---|---|---|---|
| Arousal | LOSO | -0.095 | -0.198 to -0.025 | 1.991 | 1.845 | -0.146 [-0.278, -0.006] |
| Arousal | Crossed | -0.132 | -0.278 to -0.021 | 1.998 | 1.845 | -0.153 [-0.301, -0.002] |
| Valence | LOSO | -0.043 | -0.152 to 0.038 | 2.411 | 2.409 | -0.002 [-0.117, +0.111] |
| Valence | Crossed | -0.053 | -0.162 to 0.028 | 2.404 | 2.462 | +0.058 [-0.101, +0.228] |

When films were known, film-mean baselines achieved LOSO $R^2$ of 0.266 for arousal and 0.555 for valence. Adding the sensor residual model reduced these values to 0.153 and 0.540. The paired MAE gain was -0.130 for arousal (95% interval -0.198 to -0.066) and -0.009 for valence (-0.066 to 0.051). These comparisons show no incremental advantage of this residual model over film identity. They do not transfer to unseen films.

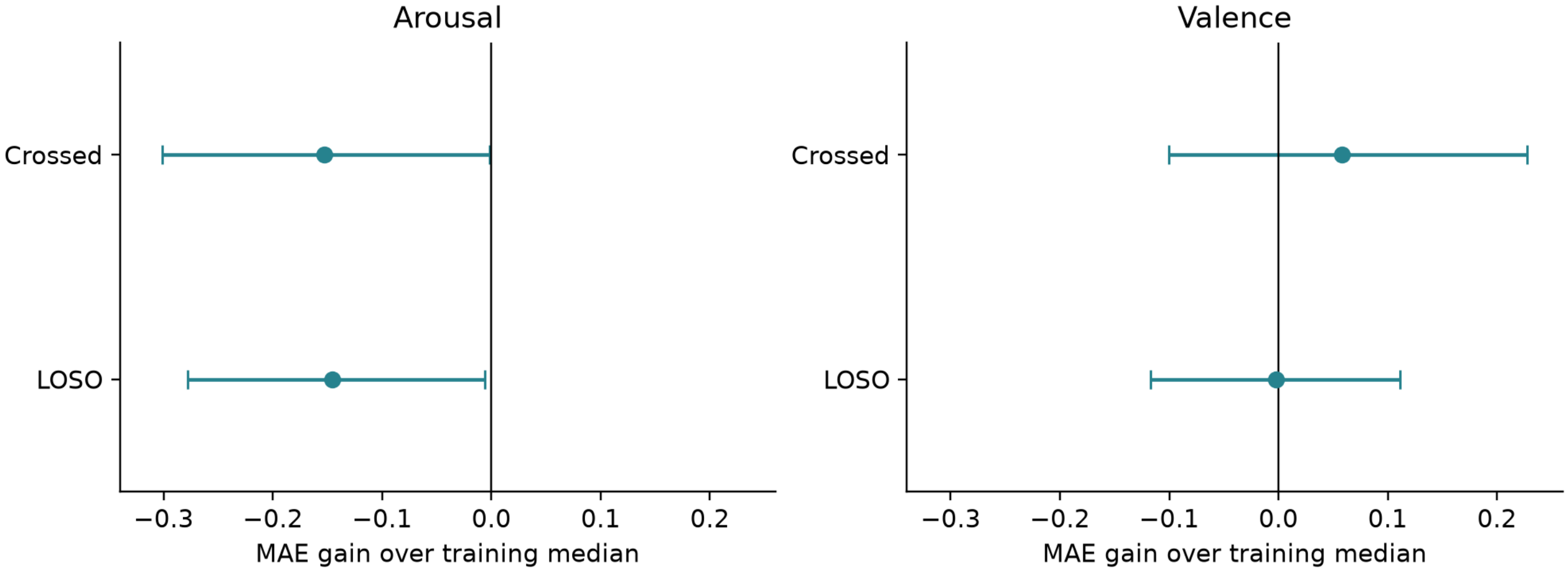

Figure 3. Paired MAE gain over the training-median baseline for the reference model. Positive values favor the sensor model. Zero denotes equal MAE. Error bars are 95% two-way bootstrap intervals based on fixed out-of-fold predictions. The overlapping training sets and absence of refitting limit interpretation as full uncertainty in deploying a newly trained model.

## 3.3 Stimulus classification and duration structure

The reduced model reached a four-class BA of 29.9% under LOSO, with a two-way interval of 22.7-37.9%, and 26.5% under crossed validation, with an interval of 17.8-36.0%. Headset-only features reached a higher descriptive BA, whereas the four oscillation descriptors did not reproduce the full headset result (Table 3). This headset-only result was not tested by permutation. The paired headset-versus-oscillation contrasts had intervals including zero. These results do not justify attributing all class information to respiration.

Table 3. Four-class balanced accuracy for fixed early windows and alternative predictors. All sensor models use the same valid cohort and forest configuration. Duration refers to the complete film length and is a diagnostic metadata predictor, not a sensor feature. Nominal balanced chance is 25%. Table entries are descriptive, not separate significance tests.

| Predictor set | LOSO BA % | Crossed BA % |
| --- | --- | --- |
| Reduced 45 | 29.9 | 26.5 |
| Headset 28 | 34.5 | 32.2 |
| Desktop 17 | 22.3 | 26.9 |
| Oscillation 4 | 27.7 | 24.2 |
| Full 70 | 31.1 | 28.8 |
| Duration only | 100.0 | 41.7 |

Clip duration alone achieved 100% LOSO classification and 41.7% under the reference crossed partition. Thus, holding out people did not prevent recognition of the categories of already represented films from duration. With the earlier full-clip representation on the same valid cohort, a summed normalized-area predictor reached 64.0% LOSO BA, whereas division by sample count reduced it to 32.2%. The reduced full-clip model reached 35.6%. Fixed-window and full-clip results differ in observation time and signal content as well as duration encoding. Their difference cannot be interpreted as a pure estimate of leakage.

The separate grouped five-fold test yielded a four-class BA of 28.4%. No permutation test reached $p<0.05$ before adjustment. Four-class BA (28.4%) gave $p=0.169$ under within-person and $p=0.106$ under film-synchronous permutation, binary arousal and valence BA gave $p=0.268$ and $p=0.190$, and arousal and valence $R^2$ gave $p=0.806$ and $p=0.454$ (all BH $q \geq 0.380$, Table B2). These tests do not prove equivalence to chance, and no p-value from them is attached to the LOSO or crossed estimates.

### 3.4 Robustness and limits of signal interpretation

Performance varied with the observation window (Table B1). The middle-window reduced model reached 34.1% BA under both LOSO and crossed validation, while continuous-rating $R^2$ remained negative. Across 20 balanced film partitions, the reduced model’s crossed class BA ranged from 27.3% to 32.2%. The headset-only model ranged from 28.8% to 34.8%. The reference partition (26.5%) lay below the range of the reduced model. These ranges describe partition sensitivity rather than confidence intervals. Exploratory nested LOSO tuning did not yield positive rating $R^2$: values ranged from -0.072 to -0.026 across model families and targets. The fixed linear comparisons on the reduced feature set gave 26.5% BA under LOSO, 28.4% under crossed validation and rating $R^2$ between -0.512 and -0.202.

The VOC-labeled headset channel had a median spectral share of 0.743 in 0.1-0.7 Hz, compared with 0.120 at the desktop. The denominator was detrended spectral power between 0.02 and 5 Hz, not total raw signal variance. Welch and autocorrelation rate estimates had only modest rank agreement ($\rho=0.337$). Neither was an independent respiratory reference. Similarly, overall recording slopes were not interpretable as isolated sensor drift. Robust slopes across pre-film VOC baselines had a median of -0.047 counts/min and a median absolute value of 0.102 counts/min. We therefore do not compare emotional-trial changes with a whole-session slope to infer a chemical detection limit.

## 4 Discussion

### 4.1 What the recordings establish

The positive control results and prediction results answer different questions. The system records consistent changes during instructed breathing and responds strongly around breath-strip administration. The pre-strip paired analysis strengthens the former result by excluding dependence on post-intervention tasks. It also shows why an unfiltered level endpoint is useful, because the initial-task filtered-amplitude comparison was less stable. Neither result demonstrates molecular selectivity. A person’s breathing, the amount of exhaled air reaching the sensor and environmental influences may change together. Because MOX elements respond to humidity as well as to reducing gases [12] and exhaled air is close to saturation, humidity is one plausible carrier of the breathing-related response. The present data cannot separate it from exhaled volatiles. A low-cost VOC gas sensor has also been used deliberately to track breathing for apnea and hypopnea detection [17]. All four nominal channels moved in the same direction in both control tasks, which is consistent with a shared non-specific response rather than compound-specific detection.

For subjective ratings, the tested models did not provide a convincing gain over simple baselines. For arousal, the sensor model was less accurate than the training median under both validation schemes. The film-mean comparison is especially informative for the known-film use case. The experimental stimulus provided much predictable variation, and the tested sensor residual model did not add useful accuracy. This is a bounded conclusion about a dataset, representation and model family. It is not evidence that affect-related chemistry is absent or that all future low-cost gas-sensing approaches must fail.

### 4.2 Why the validation question matters

The duration diagnostic exposes a concrete distinction between generalizing to a new person and generalizing to a new eliciting stimulus. A predictor can classify familiar film categories without measuring a participant’s affect. This need not involve literal use of test labels during fitting. It can arise because the task supplies a stable proxy for the assigned label. The resulting accuracy is unsuitable evidence for an unconstrained affect-sensing claim even if it is valid for recognizing a restricted experimental stimulus set. Where stimuli differ in length, a duration-only diagnostic is a simple check that can be reported alongside sensor results. Stimulus length varies in film-elicitation datasets such as MAHNOB-HCI [18], whereas fixed-length excerpts, as in DEAP [19], avoid this route.

Conversely, removing duration information is not a complete solution. Fixed windows retain film-specific timing, scene content and potentially shared behavioral responses. Crossed validation makes a stronger test, but it also reduces training data and changes the prediction problem. Differences between LOSO and crossed performance therefore should not be attributed solely to one confound. Restricted permutation tests likewise answer only the null hypotheses encoded by their exchangeability schemes. This analysis contributes a reproducible integration of these checks with physical task controls on the same recording system. It extends the use of AAQ as an exploratory resource without claiming to reproduce its original feature pipeline. In particular, the performance reported in the source publication cannot be quantitatively attributed to the duration route demonstrated here for the present predictors.

### 4.3 Limitations and implications for sensor evaluation

The effective replication is limited. The 264 trials arise from only 22 participants and 12 films, with three films per category. Repeated model fits, or film partitions, do not enlarge those populations. Conditional bootstrap intervals omit full training variability, and the number of distinct stimuli constrains stimulus-level uncertainty. The analysis is retrospective, and later sensitivity analyses were informed by initial results. Transparent retention of variants reduces selective reporting but does not transform exploration into prospective confirmation.

There is no independent measurement of respiration, humidity, temperature or chemical composition. The nominally matching devices were not cross-calibrated, and device identity is confounded with location. Breath tasks depend on instructions and timing alignment rather than verified respiratory execution. Within-window filtering and short holds further limit temporal interpretation. The strip manipulation is a useful perturbation, but neither it nor these data establish a formal detection limit or a dose-response calibration. The data contain no explicit strip timestamp, and post-task baselines followed the preceding breathing task more closely in controls (median 12.8 s) than in the strip group (44.7 s), so the group contrast also differs in recovery time. These results concern this hardware, protocol and film-elicitation setting. They should not be extrapolated to acute stress, other devices or different environments without data. The AAQ film clips may have elicited weaker states than the fear, anxiety and stress inductions for which chemosignals and skin volatiles have been reported [1], [6]. A null result under these conditions does not exclude detection under stronger induction. The sample was predominantly young and female [10].

Future evaluations should separate technical validity, physical response and predictive utility. Based on the present checks, such studies would benefit from holding out stimuli as well as participants, equalizing stimulus or observation length, reporting a duration-only diagnostic and comparing sensor models with training-median and stimulus-mean baselines. Independent respiratory and environmental references are required to characterize coupled influences, and chemical reference measurements are needed before assigning the signal to specific compounds. Logged intervention times and sufficient recovery intervals between tasks would make perturbation controls easier to interpret. Repeated sessions per person would help separate stable individual differences from session-specific conditions. Sensor outputs should be reported as channel responses rather than as VOC concentrations or total VOC (TVOC) indices unless calibrated against reference chemistry. Whether low-cost chemosensing carries affect information beyond respiration therefore remains an open question that requires studies designed for it.

## 5 Conclusion

The AAQ recordings support task-related reactivity of a mouth-near MOX system, including unfiltered breathing-task responses before strip administration and a substantial intervention-associated baseline shift. They do not provide convincing evidence that the tested sensor models improve individual arousal or valence prediction over appropriate baselines. Stimulus-class information cannot be excluded and depends on the representation and validation task. The open release of AAQ made these checks possible, and studies with references for respiration, humidity and chemical composition can build on them. A sensor that reacts is not necessarily a sensor that reads affect.

## Data and analysis availability

The source AAQ data are distributed by their creators under the terms supplied with the repository [11]. This secondary analysis used the locally supplied recordings and did not recruit participants or collect new measurements. The accompanying analysis files document feature definitions, fold assignments, seeds, software versions, input checksums and result tables. Raw recordings and participant-level derived files are not redistributed with this manuscript. No external validation dataset was used.

# References

[1] J. H. B. de Groot and M. A. M. Smeets, "Human fear chemosignaling: Evidence from a meta-analysis," Chem. Senses, vol. 42, no. 8, pp. 663-673, 2017.

[2] M. A. M. Smeets et al., "Chemical fingerprints of emotional body odor," Metabolites, vol. 10, no. 3, p. 84, 2020.

[3] J. Williams et al., "Cinema audiences reproducibly vary the chemical composition of air during films, by broadcasting scene specific emissions on breath," Sci. Rep., vol. 6, art. 25464, 2016, doi: 10.1038/srep25464.

[4] J. Wicker et al., "Cinema data mining: The smell of fear," in Proc. 21st ACM SIGKDD Int. Conf. Knowl. Discov. Data Min., 2015, pp. 1295-1304, doi: 10.1145/2783258.2783404.

[5] P. Santos, P. Roth, J. M. Fernandes, V. Fetter, and V. Vassilenko, "Real time mental stress detection through breath analysis," in Technological Innovation for Life Improvement, Springer, 2020, pp. 403-410.

[6] H. J. Martin, M. A. Turner, S. Bandelow, L. Edwards, S. Riazanskaia, and C. L. P. Thomas, "Volatile organic compound markers of psychological stress in skin: A pilot study," J. Breath Res., vol. 10, no. 4, art. 046012, 2016, doi: 10.1088/1752-7155/10/4/046012.

[7] N. Plintz, M. Vetter, and D. Ifenthaler, "Volatile organic compounds for stress detection: A scoping review and exploratory feasibility study with low-cost sensors," IEEE Access, vol. 14, pp. 150488-150502, 2026, doi: 10.1109/ACCESS.2026.3737607.

[8] K. Takahashi and I. Sugimoto, "Feasibility of emotion recognition from breath gas information," in Proc. IEEE/ASME AIM, 2008, pp. 625-630.

[9] C. M. Durán-Acevedo, J. K. Carrillo-Gómez, and C. A. Albarracín-Rojas, "Electronic devices for stress detection in academic contexts during confinement because of the COVID-19 pandemic," Electronics, vol. 10, no. 3, art. 301, 2021, doi: 10.3390/electronics10030301.

[10] J. Brooks, J. Hernandez, M. Czerwinski, and J. Amores, "Affective Air Quality dataset: Personal chemical emissions from emotional videos," arXiv:2509.15774, 2025, doi: 10.48550/arXiv.2509.15774.

[11] Microsoft, "AAQ dataset repository." https://github.com/microsoft/aaq (accessed Nov. 13, 2026).

[12] C. Wang, L. Yin, L. Zhang, D. Xiang, and R. Gao, "Metal oxide gas sensors: Sensitivity and influencing factors," Sensors, vol. 10, no. 3, pp. 2088-2106, 2010, doi: 10.3390/s100302088.

[13] S. Saeb, L. Lonini, A. Jayaraman, D. C. Mohr, and K. P. Kording, "The need to approximate the use-case in clinical machine learning," GigaScience, vol. 6, no. 5, gix019, 2017, doi: 10.1093/gigascience/gix019.

[14] S. Kaufman, S. Rosset, C. Perlich, and O. Stitelman, "Leakage in data mining: Formulation, detection, and avoidance," ACM Trans. Knowl. Discov. Data, vol. 6, no. 4, art. 15, 2012, doi: 10.1145/2382577.2382579.

[15] A. B. Owen, "The pigeonhole bootstrap," Ann. Appl. Stat., vol. 1, no. 2, pp. 386-411, 2007, doi: 10.1214/07-AOAS122.

[16] A. M. Winkler, M. A. Webster, D. Vidaurre, T. E. Nichols, and S. M. Smith, "Multi-level block permutation," NeuroImage, vol. 123, pp. 253-268, 2015, doi: 10.1016/j.neuroimage.2015.05.092.

[17] T. Röddiger, M. Beigl, M. Köpke, and M. Budde, "VOCNEA: Sleep apnea and hypopnea detection using a novel tiny gas sensor," in Proc. ACM ISWC, 2018, pp. 226-227.

[18] M. Soleymani, J. Lichtenauer, T. Pun, and M. Pantic, "A multimodal database for affect recognition and implicit tagging," IEEE Trans. Affect. Comput., vol. 3, no. 1, pp. 42-55, 2012.

[19] S. Koelstra et al., "DEAP: A database for emotion analysis using physiological signals," IEEE Trans. Affect. Comput., vol. 3, no. 1, pp. 18-31, 2012.

## Appendix A Feature definitions and model specifications

For each of eight channels, six level descriptors were calculated: mean, mean minus the 20 s pre-film baseline, standard deviation, linear slope in counts/min, range, and the difference between the last and first 8 s of the 40 s window. Eight spectral-share descriptors used detrended Welch power in 0.1-0.7 Hz divided by power strictly above 0.02 and below 5 Hz. Four headset channels each contributed mean peak prominence and its coefficient of variation. Peaks were at least 1.2 s apart and had prominence at least half the filtered channel’s standard deviation. These descriptors account for 64 features.

The remaining six features were the dominant frequency of the normalized headset composite, its standard deviation, its detected peak count, mean interpeak interval, coefficient of variation of intervals, and the analogous desktop-composite standard deviation. Welch analysis used the whole 40 s window. Coefficients of variation required more than two peaks or intervals, as specified in the extraction code. The reduced 45-feature set omitted the eight absolute means, eight ranges, eight level standard deviations and composite peak count. Its four-feature oscillation subset contained dominant frequency, composite standard deviation, mean interval and interval coefficient of variation. No quality-control columns or target labels entered the feature matrix.

The fixed linear comparisons used ridge alpha=10 and logistic C=1 with a maximum of 3,000 iterations. The later nested LOSO grid comprised random-forest minimum leaf sizes {3, 10} and maximum-feature fractions {0.33, 1.0}, ridge alpha values {0.01, 0.1, 1, 10, 100, 1000}, and logistic C values {0.001, 0.01, 0.1, 1, 10}. Forests used 300 trees throughout. Inner-fold selection maximized negative MAE for regression or balanced accuracy for classification. Preprocessing was refitted within each inner training fold. This tuning evaluated person generalization only.

Sensitivity exclusions removed the clock-corrected session, two sessions flagged for weak oscillatory structure, or all three. These exploratory exclusions were not used to redefine the main cohort. Additional fixed-model seeds were 0 and 42. The full machine-readable model tables retain these analyses rather than reporting only the best observed configuration.

## Appendix B Additional results and analysis chronology

Table B1. Window and filter sensitivity for the reduced reference forest. Class values are balanced accuracy. Continuous-rating values are $R^2$. Early denotes seconds 5-45 with 0.1-0.7 Hz filtering. Middle and late change timing only. Wide and narrow retain the early window with 0.08-0.8 and 0.15-0.5 Hz filtering. Every cell uses 264 trials from the same 22 participants.

| Variant | Class LOSO | Class crossed | Arousal LOSO | Arousal crossed | Valence LOSO | Valence crossed |
| --- | --- | --- | --- | --- | --- | --- |
| early | 0.299 | 0.265 | -0.095 | -0.132 | -0.043 | -0.053 |
| middle | 0.341 | 0.341 | -0.020 | -0.066 | -0.063 | -0.134 |
| late | 0.326 | 0.292 | -0.050 | -0.052 | -0.052 | -0.133 |
| wide | 0.284 | 0.277 | -0.084 | -0.157 | -0.044 | -0.052 |
| narrow | 0.295 | 0.273 | -0.112 | -0.156 | -0.064 | -0.091 |

Table B2. Matched prediction permutation tests. Every observed statistic uses participant-grouped five-fold validation, 300 trees and 999 permutations. Class and quadrant scores are balanced accuracy. Rating scores are $R^2$. BH q-values adjust the six tests together. These p-values do not test the LOSO or crossed statistics in Tables 2 and 3.

| Target | Permutation | Group 5 score | p | BH q |
| --- | --- | --- | --- | --- |
| Arousal rating | within person | -0.114 | 0.806 | 0.806 |
| Four classes | film synchronous | 0.284 | 0.106 | 0.380 |
| Four classes | within person | 0.284 | 0.169 | 0.380 |
| Arousal quadrant | film synchronous | 0.519 | 0.268 | 0.402 |
| Valence quadrant | film synchronous | 0.530 | 0.190 | 0.380 |
| Valence rating | within person | -0.048 | 0.454 | 0.545 |

Across 45 reduced features and three ratings, seven of 135 mean within-person correlation tests had nominal $p<0.05$. None survived BH adjustment. The largest absolute mean correlation was 0.178. Mixed models evaluated seven standardized features against person-centered arousal and valence with elapsed time, using participant intercepts or crossed participant and film intercepts. None of the 14 rating coefficients within either model family survived correction. Boundary variance and convergence warnings were retained in the output. These diagnostics neither establish equivalence to zero nor identify causal effects.

An earlier full-clip composite-covariation association with arousal remained nominally significant after exclusion of the failed headset session ($p=0.0023$ in the corresponding earlier specification). It was not stable in the fixed-window version ($p=0.236$). Exclusion alone therefore did not remove that association. Changing window duration also changes precision and temporal coverage, so this sensitivity is not proof of a duration artifact.

The independent autocorrelation calculation lacked an estimate in seven early windows. Its rate agreement with the Welch estimate was modest (Spearman $\rho=0.337$), despite a median absolute difference of approximately one cycle/min. Descriptive limits of agreement extended from approximately -14.0 to +13.1 cycles/min. Two algorithms applied to the same signal do not constitute independent physiological validation. Cue offsets from -2 to +2 s retained a negative median standardized first-hold VOC response, although magnitude and participant consistency varied.

A participant-label classifier using random stratified folds achieved 99.6% accuracy with the full fixed-window feature set and 97.7% using absolute levels alone. The reduced and oscillation-only sets achieved 74.2% and 33.3%, respectively. Because each participant contributed only one session, these are within-session identification results. They do not establish cross-session biometrics, a causal effect of room air, or the amount of inflation in a specific affect model.

The reference reanalysis plan preceded the new fixed-model results but followed the earlier manuscript analyses. It was not preregistered. Nested tuning, further drift checks, paired pre-strip controls and the emphasis on rating-baseline comparisons were later additions. The exclusion of two control participants and the comparison of recovery intervals between groups were added on 25 November 2026 after a timing audit of the breathing tasks. The 12 November paired-control plan specified four channels, two endpoints and three task selections before those additional computations. All 24 combinations are retained in the accompanying analysis files. The manuscript does not replace the reference model with the best observed sensitivity variant. Principal computation used seed 20261111. Paired pre-strip bootstrap computations used 20261112. Input checksums and exact package versions are recorded with the reproducibility files.